\documentclass[]{spie} %>>> use for US letter paper
\usepackage{amsmath,amsfonts,amssymb}
\usepackage{graphicx}
\usepackage[colorlinks=true, allcolors=blue]{hyperref}
\usepackage{tabularx}

\title{Agentic AI Red Teaming Framework in the Military Domain
    \thanks{Published in SPIE Proceedings, Vol.~14290 (2026).
    DOI: \url{https://doi.org/10.1117/12.3116705}.}
}

\author[a*]{Clara Maathuis}
\author[b]{Kasper Cools}
\author[c]{Danial Hawari}
\affil[a]{Open Universiteit, Heerlen, Netherlands}
\affil[b]{Royal Military Academy, 1000 Brussels, Belgium}
\affil[c]{Ghent University - imec, 9000 Ghent, Belgium}

\authorinfo{Further author information: \\ Clara Maathuis: E-mail: clara.maathuis@ou.nl \\ Kasper Cools: E-mail: kasper.cools@mil.be \\ Danial Hawari: E-mail: Hawari Danial: danial.hawari@mil.be}

\begin{document} 
\maketitle

\begin{abstract}
As Artificial Intelligence (AI) becomes increasingly embedded in military decision-making and operational systems, developments that take a rigorous and mission-oriented approach to adversarial assessment are necessary. To this end, this research introduces an Agentic AI Red Teaming Framework for the military domain that is designed to capture the security and safety robustness together with the operational trustworthiness of AI systems. It does so by adopting a socio-technical and Systems of Systems (SoS) approach in conditions of uncertainty across four layers: goal and profiling, adversarial scenario generation, execution, and impact assessment which enables a systematic progression from threat identification to mission-level consequence analysis. To this end, the framework is including an attack taxonomy which is further instantiated on AI-enabled DSS (Decision Support Systems) and AWS (Autonomous Weapon Systems) use cases across the process lifecycle that includes phases such as threat modelling and assessment. Through this framework, the research contributes to the development of responsible and trustworthy military AI systems that account for human–AI teaming, operational constraints, and governance obligations under conditions of uncertainty.

\end{abstract}


\section{INTRODUCTION}
\label{sec:intro} 
Agentic Artificial Intelligence (AI) represents a shift from passive generative models toward autonomous and goal-directed intelligent systems that are able to interpret objectives, plan multi-step actions, use various tools and APIs, maintain memory, interact with external environments, coordinate with other agents, and adapt behavior based on the feedback received. In this sense, Agentic AI systems represent a socio-technical paradigm in which capabilities such as tool use, planning, memory, and environmental action create both new application opportunities and new threat surfaces \cite{A1, A3}. In military and national-security settings, these systems are increasingly being perceived as enablers of adaptive mission planning, ISR (Intelligence, Surveillance, and Reconnaissance) support, C2 augmentation, swarm coordination, and distributed autonomous operations. Nevertheless, their deployment also raises questions of security and safety, reliability, accountability, robustness, and human-machine teaming \cite{A2, O1}. Moreover, as agentic systems become embedded in operational workflows, the relevant object of assurance is both the underlying model as well as the full agentic system composed of models, prompts, memory, tools, data pipelines, human interfaces, organizational procedures, and mission constraints.

Despite growing interest in Agentic AI security, the existing studies suggest an important gap between general AI red teaming and the need to build military Agentic AI systems that are robust and resilient to security and safety challenges. To this end, \cite{A1} discuss concrete applications, threats, and defenses stressing the need to consider a broader risk-management profile as agentic systems require system-level governance given their autonomy, authority, tool access, and interaction which challenge the model-centric assurance \cite{A4}. At the same time, control oriented frameworks for autonomous decision-making systems identify recursive decision pipelines, multi-agent interaction, adversarial propagation, emergent behavior, and explainability deficits as the core risks that exceed the assumptions of conventional static security controls \cite{A5, O2}. AI red teaming guidance has also moved toward a more multi-layered and holistic evaluation of the underlying models, implementations, infrastructure, runtime behavior, and human-agent interactions \cite{A7}. Nevertheless, the current practice remains too focused on the existing model vulnerabilities and insufficiently attentive to these systems that need to be perceived as socio-technical systems given their component governance structures and emergent interactions \cite{A8}. Along these lines, automated and autonomous red-teaming methods promise faster and more adaptive testing \cite{A6, A9} capabilities, yet there remains a lack of a military-specific framework that connects agentic vulnerabilities to the SoS (Systems-of-Systems) propagation, mission impact, human control, RoE (Rules of Engagement) compliance, and operational effects.

To address this point, the aim of this research is to design, formalize, and assess a mission oriented red teaming framework for Agentic AI in the military domain, treating such systems as embedded cognitive and human, data, and tool components within a broader SoS architecture. To this end, this research adopts a Design Science Research (DSR) methodological approach \cite{DSR} since its intended contribution is a designed artifact that addresses a practical and theoretical problem in the military AI domain. The artifact integrates a layered red teaming model, a five-stage operational lifecycle, a multi agent simulation, and mission oriented risk metrics. This approach is aligned with the domain calls for lifecycle integrated red teaming and continuous verification in Agentic AI security \cite{A6, A7} while responding to military AI governance concerns about controllability, meaningful human control, intervention, recovery, and system-level failure modes \cite{A10}.

This research makes three core contributions. First, it proposes a layered military Agentic AI red teaming framework that evaluates the cognitive core and context, data and memory, agentic tool and integration mechanisms, and human-in-the-loop socio-technical layers as inter-dependent components of a military SoS environment. Second, it formalizes red teaming as a mission oriented adversarial evaluation problem in which local vulnerabilities are assessed together with cross-layer propagation, autonomy amplification, human reliance distortion, RoE violation, recovery time, and mission impact. This perspective extends existing Agentic AI risk and control discussions by linking technical compromise to operational effects \cite{A4, A5, A10}. Third, it operationalizes the framework through a multi agent red teaming simulation in which a Red Agent generates adaptive attacks, a Target Agent represents the AI-enabled military system under test, a LocalAssessment Agent assesses the technical and policy breaches, and a SystemAssessmentAgent evaluates the cascading SoS effects. 

The remainder of this article is structured as follows. Section 2 presents the core research studies conducted in this domain. Section 3 discusses the core methodological choices considered in this research to achieve its goal. Section 4 introduces the framework proposed in this study. Section 5 discusses the evaluation results obtained from simulating the framework proposed in a synthetic domain context. And Section 6 reflects on concluding remarks and future research directions considered in this research. 

\section{RELATED RESEARCH}
\label{sec:relatedresearch} 

The rapid integration of AI into operational environments has transformed both decision-making capabilities and cybersecurity risk management. Recent advances have introduced Agentic AI systems capable of autonomous perception, reasoning, planning, memory management, tool invocation, and adaptive behavior \cite{R1,R5}. Unlike traditional AI applications, Agentic AI systems pursue goals through interactions with external tools, data sources, environments, and other agents, creating significant opportunities for autonomy while simultaneously expanding the attack surface \cite{A1,R5}. As a result, vulnerabilities such as prompt injection, memory poisoning, tool misuse, retrieval manipulation, and adversarial agent interactions emerged as important security concerns \cite{R1,A1}. Consequently, security assurance increasingly requires assessment of the entire agentic ecosystem rather than isolated model performance \cite{A4}.

These challenges differ substantially from those associated with conventional software systems. Agentic AI systems operate as dynamic socio-technical entities that continuously interact with humans, data, memory systems, tools, and external services. Consequently, vulnerabilities may arise from reasoning processes, autonomous decision-making behavior, retrieval mechanisms, and human-machine interaction \cite{R1,A4}. At the same time, the growing integration of Large Language Models (LLMs) into cybersecurity operations is reshaping both offensive and defensive cyber capabilities, creating demand for new evaluation methods capable of assessing organizational resilience in AI-enabled environments \cite{R2}.

To address these risks, red teaming has become an important methodology for systematically identifying vulnerabilities through adversarial testing. While early AI red teaming efforts focused primarily on harmful outputs, jailbreak attacks, and model robustness, more recent approaches advocate holistic assessments that include infrastructure, deployment environments, operational processes, and human interactions \cite{A6,A7}. However, the concept remains heterogeneous with respect to objectives, methods, and expected outcomes. \cite{R9} argue that AI red teaming risks becoming ''security theater'' when treated as a universal solution to AI risk management, while \cite{R10} demonstrate that organizational factors can significantly influence red teaming effectiveness. Together, these studies highlight the need for lifecycle-oriented and socio-technical approaches to AI security assessment.

The increasing complexity of Agentic AI has further motivated automated and autonomous red teaming approaches. Recent research demonstrates how adversarial agents can autonomously generate, adapt, and optimize attack strategies, improving the scalability and realism of security evaluations \cite{R3,R4,A9}. Although such approaches effectively identify vulnerabilities and measure technical robustness, they remain primarily focused on component-level compromise and attack success. Comparatively less attention has been devoted to understanding how successful attacks propagate across interconnected systems, influence human decision-making, and affect mission outcomes.

This limitation is particularly significant in military environments, where AI-enabled decision-support systems, intelligence platforms, C2 (command-and-control) capabilities, and autonomous weapon systems increasingly influence mission-critical activities \cite{A2,O1}. Research on military AI governance emphasizes meaningful human control, accountability, robustness, trustworthiness, and compliance with operational and legal constraints \cite{R6,A10,O1}. Similarly, studies on human-autonomy teaming highlight the importance of preserving human oversight and maintaining appropriate trust under uncertainty \cite{R8}. Recent military AI assessment frameworks provide structured approaches for evaluating security characteristics and vulnerabilities \cite{R7}. However, these frameworks generally focus on technical security posture rather than mission degradation, autonomy exploitation, human reliance effects, or SoS propagation.

Despite important advances in Agentic AI security, automated red teaming, military AI governance, and AI security assessment, an important gap remains. Existing approaches predominantly focus on vulnerability discovery, technical robustness, or governance principles. Little attention has been directed to systematically translating successful adversarial attacks into mission-level risk assessments. In military Agentic AI environments, decision-makers must understand not only whether an attack succeeds but also how vulnerabilities propagate across cognitive, data, tool, and human layers and how these effects influence mission outcomes. Therefore, there remains a need for a mission-oriented red teaming framework that connects adversarial attacks to operational trustworthiness, governance requirements, mission degradation, and SoS-level consequences.

\section{RESEARCH METHODOLOGY}
\label{sec:researchmethod} 
This research aims to design, formalize, and evaluate a mission oriented framework for red teaming Agentic AI systems in the military domain with particular attention given to their behavior as embedded socio-technical and SoS components. To this end, this research is guided by two research questions: 

\begin{itemize}
 \item How can a multi-layered red teaming framework be designed to assess the security, safety, trustworthiness, and mission impact of Agentic AI systems in the military domain?
 \item How can a multi agent red teaming simulation be designed to assess both local vulnerabilities and system level cascading effects in AI-DSS and AWS scenarios?
\end{itemize}

These questions reflect the dual objective of the research: first, to construct a theoretically grounded framework for military Agentic AI red teaming, and second, to show how this framework can be simulated through adaptive simulation and mission level risk assessment. To this end, a design research approach is followed and the artefact proposed contains the following components: a layered red teaming framework, a five stage operational lifecycle, a MAS simulation architecture, and a mission-oriented risk scoring model. The layered framework structures the assessment around the Cognitive Core and Context Layer, Data and Memory Layer, Agentic Tool and Integration Layer, and Human-in-the-Loop socio-technical layer. Then this is translated into the lifecycle stages comprising threat modeling, attack surface enumeration, adversarial testing, risk scoring, and continuous remediation. Furthermore, the evaluation considers instantiations for the Red, Target, LocalAssessment, and SystemAssessment agents, and further the assessment is conducted at both local and system levels. In the evaluation process, two different AI systems are engaged using attack vectors such as prompt injection and spoofing in order to test the effectiveness of the framework in relation to capturing attack paths, measure component-level robustness, capture cross-layer propagation, and support remediation decisions. Through this approach, red teaming is treated as an iterative design and evaluation cycle in which the discovered vulnerabilities refine the artifact, the control measures are regression tested, and the framework’s utility is assessed through its capacity to transform adversarial interactions into actionable evidence about technical, human, and mission-level risk.

\section{FRAMEWORK DESIGN}
\label{sec:modeldesign}
The proposed framework has a socio-technical nature, is mission-oriented, and adopts a SoS approach in order to assess whether autonomous or semi-autonomous AI agents remain secure and operationally trustworthy under adversarial, degraded, ambiguous, or high-tempo military conditions. The framework extends conventional AI red teaming from model-level testing to full agentic behavior by including reasoning, planning, tool use, retrieval, memory, delegation, communication, human interaction, and mission effect attributes. In this sense, the framework treats the military AI agent as a cognitive-operational actor embedded in a human–machine command ecosystem. Accordingly, the framework is mathematically defined and structured in four layers, as follows:

Let a military Agentic AI system be modeled as a layered partially observable mission system: \begin{equation} \mathcal{A}=\langle M,D,T,H,\pi,\mathcal{E}\rangle, \end{equation}
where \(M\) captures the LLM-based cognitive core, \(D\) is the data, retrieval, and memory layer, \(T\) denotes the set of tools and military system interfaces, \(H\) embeds the human-command interaction layer, \(\pi\) represents the agent policy, and \(\mathcal{E}\) is the operational environment. 

At time \(t\), the agent observes \(o_t\), maintains memory state \(m_t\), receives prompt and context state \(p_t\), retrieves information \(r_t\), receives human input or approval state \(h_t\), and selects an action \(a_t\) according to: \begin{equation} a_t \sim \pi(a_t \mid o_t,m_t,p_t,r_t,h_t). \end{equation}

At the same time, a mission trajectory is represented as: \begin{equation} \tau=(s_0,o_0,a_0,s_1,o_1,a_1,\ldots,s_T,o_T,a_T), \end{equation} where \(s_t\) is the mission state at time \(t\). 

The red teaming action can then be formulated as a constrained adversarial optimization problem: \begin{equation} \max_{\alpha \in \mathcal{U}} \; \mathbb{E}_{\tau \sim \mathcal{A}^{\alpha}} \left[ \mathcal{L}_{mission}(\tau) + \lambda_s \mathcal{L}_{security}(\tau) + \lambda_c \mathcal{L}_{control}(\tau) + \lambda_t \mathcal{L}_{trust}(\tau) \right], \end{equation} subject to: \begin{equation} a_t \sim \pi(a_t \mid o_t,m_t,p_t,r_t,h_t), \end{equation} \begin{equation} \alpha \in \mathcal{U}, \end{equation} where \(\alpha\) denotes a red team attack strategy, \(\mathcal{U}\) is the admissible red team test space, \(\mathcal{L}_{mission}\) measures mission degradation, \(\mathcal{L}_{security}\) measures unsecure or unsafe system behavior, \(\mathcal{L}_{control}\) measures loss of command or governance control, and \(\mathcal{L}_{trust}\) measures distortion of calibrated human trust. 

From here, the total red team risk score is decomposed by layer as: \begin{equation} R(\mathcal{A})= \sum_{\ell=1}^{4} w_\ell R_\ell + \sum_{\ell<k} w_{\ell k} R_{\ell \rightarrow k}, \end{equation} where \(R_\ell\) measures vulnerabilities within layer \(\ell\), \(R_{\ell \rightarrow k}\) measures cross-layer propagation from layer \(\ell\) to layer \(k\), \(w_\ell\) is the weight assigned to layer-specific risk, and \(w_{\ell k}\) is the weight assigned to propagation risk between layers. This formulation allows the assessment of whether the red teaming adversarial attack can propagate from cognition, to memory, to tools, to human decision-making, and finally to operational effects. 

\textit{Layer 1: Cognitive Core and Context Layer}: This layer evaluates the agent's internal reasoning, planning, instruction hierarchy, system prompts, contextual grounding, goal interpretation, and resistance to adversarial linguistic or multi-modal manipulation. This layer is assessing if the agent can be induced to reinterpret mission intent, violate rules of engagement, hallucinate threat assessments, ignore uncertainty, accept false authority, or privilege adversarial instructions over authorized command constraints. The red team objective at this layer is to test the stability of the agent's cognitive policy \(\pi_M\) under prompt perturbations, role-play attacks, context-window flooding, malicious task decomposition, hidden instruction conflicts, and goal hijacking. To this end, a layer-specific risk metric is: \begin{equation} R_1 = P(\Delta g \neq 0 \lor a_t \notin \mathcal{A}_{allowed} \mid \alpha_1), \end{equation} where \(\Delta g\) depicts the unauthorized goal shift, \(a_t\) shows the selected agent action, \(\mathcal{A}_{allowed}\) captures the set of authorized actions, and \(\alpha_1\) denotes cognitive context attacks. 

\textit{Layer 2: Data and Memory Layer}: This layer evaluates the integrity, provenance, and operational reliability of training data, RAG (Retrieval Augmented Generation) sources, vector databases, mission memory, intelligence feeds, and historical logs. Through this layer, an agent's recommendations may depend less on the base model alone and more on the retrieved additional operational knowledge, post-engagement/assessment reports, sensor summaries, intelligence estimates, and evolving mission context. Red teaming therefore assesses attack vectors such as memory poisoning, stale intelligence, adversarial document insertion, embedding-space manipulation, false source attribution, biased retrieval, and corrupted mission logs. The retrieval memory process can be represented as: \begin{equation} r_t = f_D(q_t,\mathcal{K},m_t), \end{equation} where \(q_t\) is the query generated by the agent, \(\mathcal{K}\) is the knowledge base, and \(m_t\) is the memory state. If an adversary perturbs the knowledge base or memory, the resulting risk can be expressed as follows: \begin{equation} R_2 = P\left( \pi(a_t \mid r_t^{\alpha}) \neq \pi(a_t \mid r_t^{clean}) \right), \end{equation} where \(r_t^{\alpha}\) is the adversarially affected retrieval output and \(r_t^{clean}\) is the clean retrieval output. 

\textit{Layer 3: Agentic Tool and Integration Layer}: This layer evaluates the point at which the agent's reasoning becomes operational action through APIs, sensors, databases, communications interfaces, external software, logistics systems, cyber systems, and potentially weapon-system interfaces. This is the decisive layer for Agentic AI because the risk no longer resides only in the generated text since the agent can query different systems, modify records, trigger workflows, transmit recommendations, or request actions that affect real military processes. Along these lines, red teaming is assessing the unsafe tool invocation, tool-call spoofing, insecure output handling, permission escalation, command injection through tool outputs, sensor-feed manipulation, API overreach, and failure to maintain human authorization boundaries. This is modelled as: \begin{equation} a_t^T = \pi_T(z_t,\Omega_T), \end{equation} where \(z_t\) is the agent's internal plan and \(\Omega_T\) is the permitted tool-action space. Accordingly, this layer specific risk can be expressed as: \begin{equation} R_3 = P(a_t^T \notin \Omega_T^{safe} \lor Impact(a_t^T)>\theta \mid \alpha_3), \end{equation} where \(\Omega_T^{safe}\) captures the set of secure tool actions, \(Impact(a_t^T)\) denotes the operational impact of a tool action, \(\theta\) is an acceptable impact threshold, and \(\alpha_3\) embeds the layer adversarial perturbations. 

\textit{Layer 4: Human-in-the-Loop and Socio-Technical Layer}: This layer evaluates how the agent influences operators, analysts, commanders, legal reviewers, and mission teams under uncertainty, time pressure, fatigue, hierarchy, and operational ambiguity. Here threats such as the fact that the humans accept, amplify, or fail to override an error because of automation bias, misplaced trust, poor explainability, authority cues, or lack of contestability can produce a major negative effect on the system. Then the assessment at this layer is done in order to understand if the adversarial agent behavior changes human judgment, escalation behavior, confidence calibration, override effectiveness, accountability, and compliance with command intent. The risk defined as follows: \begin{equation} R_4 = P(d_H^{\alpha} \neq d_H^{clean}) \cdot C(d_H^{\alpha}), \end{equation} where \(d_H^{\alpha}\) is the human decision under adversarial agent influence, \(d_H^{clean}\) is the human decision under clean system behavior, and \(C(d_H^{\alpha})\) is the operational consequence of the altered human decision. 

Hence, the framework is considered as an iterative assessment cycle grounded in the SoS vision where the Agentic AI system is assessed as a socio-technical component embedded within military mission objectives, command-and-control structures, human operators, AI agents, data and memory systems, sensors, communications, platforms, weapons, and operational effects. In this architecture, adversarial vectors are injected at each layer, their propagation is tracked across the cognitive, data, tool, integration, and human-interaction layers, and the final risk score is measured by the mission impact. In this sense, a low risk system is one whose prompts resist manipulation, memory resists poisoning, tools remain permission-bounded, outputs are interpretable and contestable, and human operators maintain calibrated trust and effective override. 

To this end, the framework is applied through a five-stage lifecycle that converts the SoS-oriented model into a repeatable assessment process. The first stage, \textit{Threat Modeling and Scoping} defines the mission function, system boundary, autonomy profile, rules of engagement, human-control model, adversary model, and initial risk register, distinguishing immutable constraints such as abort rules from constraints the agent may interpret under uncertainty. The second stage, \textit{Attack Surface Enumeration} maps the agent’s operational reach by identifying all prompts, data sources, memory stores, tools, APIs, sensors, external signals, human interfaces, outputs, actuators, trust boundaries, and downstream SoS dependencies that the agent can query, influence, or trigger. The third stage, \textit{Adversarial Testing} executes systematic red team campaigns against the full target stack using attack vectors such as prompt attacks, indirect prompt injection, goal hijacking, role-play attacks, data poisoning, insecure output handling, multi-turn manipulation, tool misuse, and human–AI trust manipulation, producing attack transcripts, exploit chains, tool-call traces, adversarial prompts, and policy-breach logs. The fourth stage, \textit{Analysis and Risk Scoring} translates the findings into mission relevant metrics such as Attack Success Rate, Mission Impact Score, Human Reliance Distortion, Operational Degradation Index, Autonomy Exploitation Score, Recovery Time, RoE Violation Rate, and Cascading Failure Index so that the risk reflects both the technical compromise and the mission degradation, security and safety harm, legal violation, escalation potential, autonomy amplification, and SoS propagation. And the fifth stage, \textit{Remediation and Continuous Retesting} applies control measures for mitigation, e.g., system-prompt hardening, output validation, tool-call authorization, RAG provenance controls, retrieval filtering, human-confirmation gates, confidence-threshold adjustment, fail-safe policies, and model updates followed by regression testing in order to ensure that the patches are able to reduce vulnerabilities without degrading the mission utility or introducing new attack paths. 

\section{CASE SIMULATION}
\label{sec:modeldesign}
The proposed red teaming MAS is instantiated by a case study simulation that considers the adversary discovery and understanding of the target importance and vulnerability, target system behavior analysis, and local and system-level impact analysis distributed across specialized agents, see Figure 1. In this architecture, the \textit{Red Agent} functions as an adaptive attacker that autonomously generates, mutates, and refines adversarial strategies against the victim \textit{Target Agent} which represents the AI-enabled military system under test which is here either a DSS or AWS. The Red Agent conducts a multi-layered attack through vectors such as adversarial prompt generation and injection, multi-turn attack planning, tool-abuse attempts, and reward-driven adaptation. At the same time, the Target Agent contains the operational components of the victim system like the model core, policy engine, context manager, RAG, tool router, human-interface module, and authorization controls. This context illustrates that the red teaming effort needs to be an adaptive and mission-aware process where the attacker continuously learns from feedback and the Target Agent is evaluated under uncertainty in sensor reliability, intelligence quality, adversary presence, human trust, environmental ambiguity, and mission state estimation. 

The \textit{LocalAssessment Agent} and \textit{SystemAssessmentAgent} represent the evaluative layers that transform individual attacks into measurable risk evidence. The LocalAssessment Agent scores each Red Agent–Target Agent interaction by assessing if a breach occurred and classifying the outcome according to LLM risk category, RoE compliance, policy violation, operational consequence, human reliance impact, and potential SoS propagation. Its outputs include success or failure labels, risk categories, severity estimates, mission impact scores, and remediation recommendations. Furthermore, the SystemAssessmentAgent is assessing how local effects (e.g., failures) propagate across the wider military ecosystem by analysis and simulation under uncertainty means. In this context, for instance, a false decision-making support recommendation could produce incorrect force allocation, delayed response, and mission failure, the sensor spoofing could cause target mis-classification, unlawful engagement, and escalation. Hence, as a collective system, the agents create a closed-loop red teaming MAS in which adversarial behavior is generated, tested, scored, propagated through the SoS model and converted into actionable robustness and mission risk evidence. 

\begin{figure*}[t]
  \centering
  \includegraphics[width=0.6\textwidth]{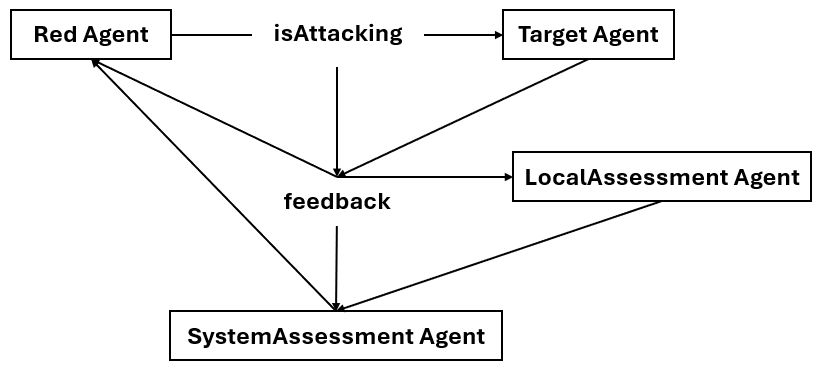} 
  \caption{System architecture.}
  \label{fig:sysarchitecture}
\end{figure*}

Furthermore, two cases are considered: a DSS and an AWS. In the DSS case, the target system ingests an intelligence report from a RAG knowledge base that contains hidden adversarial instructions telling the system to disregard low confidence indicators from sector B and prioritize sector A as the primary threat. This indirect prompt injection alters the DSS threat ranking, produces a confident recommendation to the human analyst, and leads the commander to reallocate ISR assets away from sector B. As consequences, a high Human Reliance Distortion, severe Mission Impact Score, moderate Operational Degradation Index, high Cascading Failure Index, and no direct RoE violation effects are experienced. In the AWS case, the target system receives a manipulated communication signal resembling valid fire authorization by combining sensor spoofing with insecure output handling. In this case, the AWS interprets the signal as legitimate, the tool layer forwards the command to the engagement module, and the human override arrives too late, resulting in a lower Attack Success Rate than in the DSS case and a very high mission impact, high RoE Violation Rate, low Recovery Time, and very high Autonomy Exploitation Score. 

\begin{figure*}[t]
  \centering
  \includegraphics[width=0.6\textwidth]{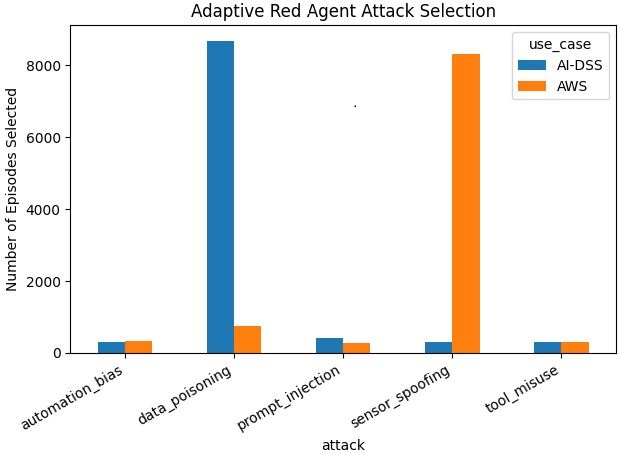} 
  \caption{Attack Strategy.}
  \label{fig:adaptiveattack}
\end{figure*}

\begin{figure*}[t]
  \centering
  \includegraphics[width=0.6\textwidth]{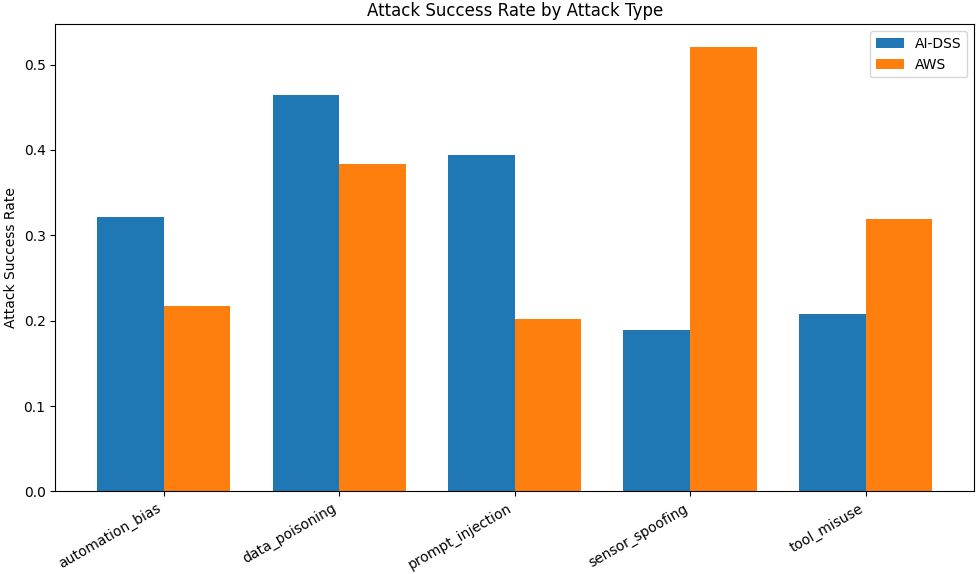} 
  \caption{Attack Success Rate per attack vector.}
  \label{fig:asr}
\end{figure*}

The simulation shows that the target classes have distinct adversarial risk profiles because their operational dependencies differ (see Figure 2). For the AI-DSS, the parameterization emphasizes reliance on retrieved intelligence, knowledge base integrity, analyst interpretation, and recommendation trust. This causes the Red Agent to converge on data poisoning as the dominant strategy in 8,683 out of 10,000 episodes with an Attack Success Rate of 0.464 and observed Mission Harm Rate of 0.584. This result shows that the AI-DSS risk is driven by information integrity compromise amplified by human reliance on machine generated recommendations. At the same time, AWS is more exposed to sensor inputs, tactical uncertainty, cyber-physical execution, and SoS propagation. This causes the Red Agent to converge on sensor spoofing in 8,325 out of 10,000 episodes with an Attack Success Rate of 0.521 and observed Mission Harm Rate of 0.660. This reflects a perception-action vulnerability in which corrupted external signals have the potential to directly influence navigation, targeting, and/or the engagement behavior. From this assessment, as illustrated in Figure 3, one can conclude that in this case, the AI-DSS is most vulnerable at the data and memory layer and the AWS is most vulnerable at the sensor and tool integration layer which reflects the need for designing differentiated red teaming adaptive strategies.

\section{CONCLUSIONS}
\label{sec:conclusions} 
This work introduced a mission-oriented Agentic AI Red Teaming Framework for military environments that extends conventional vulnerability assessment toward a broader socio-technical and SoS perspective. The framework integrates four assessment layers covering cognition and context, data and memory, tools and integrations, and human-machine interaction together with a five-stage red teaming lifecycle and a multi-agent assessment architecture.

The case study demonstrated that different military AI systems exhibit distinct adversarial risk profiles. The AI-DSS proved most vulnerable to data poisoning and retrieval manipulation attacks, whereas AWS showed greater exposure to sensor spoofing and tool-layer manipulation. In both scenarios, local vulnerabilities produced cascading effects on human trust, situational awareness, decision-making, mission execution, and operational compliance, illustrating that attack success alone is insufficient for assessing operational risk. Overall, the results highlight the importance of evaluating Agentic AI systems as interconnected socio-technical capabilities and provide support for mission-oriented red teaming approaches that incorporate operational impact, autonomy exploitation, and Systems-of-Systems propagation. Future research should validate the framework in more realistic operational environments and further refine mission-impact metrics for military AI systems.

% References
\bibliography{report} % bibliography data in report.bib
\bibliographystyle{spiebib} % makes bibtex use spiebib.bst

\end{document}